\documentclass[twocolumn]{aastex631}

\usepackage{makecell}
\usepackage{booktabs}

\shorttitle{Star forming clumps in the tails of jellyfish galaxies}
\shortauthors{Wille et al.}

\graphicspath{{./}{figures/}}

\begin{document}

\title{Far from the galactic crowd: star forming clumps in the tails of jellyfish galaxies}

\author[0000-0001-6687-0402]{Andressa Wille}
\affiliation{Departamento de Astronomia, Instituto de Física, Universidade Federal do Rio Grande do Sul, Porto Alegre, RS 90040-060, Brazil}
\email{andressa.wille@ufrgs.br}  

\author[0000-0003-3220-0165]{Ana L. Chies-Santos}
\affiliation{Departamento de Astronomia, Instituto de Física, Universidade Federal do Rio Grande do Sul, Porto Alegre, RS 90040-060, Brazil}

\author[0000-0001-7207-4584]{Rafael S. de Souza}
\affiliation{Centre for Astrophysics Research, University of Hertfordshire, Hatfield AL10 9AB, UK}
\affiliation{Departamento de Astronomia, Instituto de Física, Universidade Federal do Rio Grande do Sul, Porto Alegre, RS 90040-060, Brazil}

\author[0000-0003-3575-8316]{Augusto E. Lassen}
\affiliation{European Southern Observatory, Karl-Schwarzschild-Stra{\ss}e 2, 85748 Garching bei M{\"u}nchen, Germany}

\author[0000-0002-4102-1751]{Charles J. Bonatto}
\affiliation{Departamento de Astronomia, Instituto de Física, Universidade Federal do Rio Grande do Sul, Porto Alegre, RS 90040-060, Brazil}

\begin{abstract}

Jellyfish galaxies offer a striking example of how ram-pressure stripping can give rise to new sites of star formation well beyond galactic disks. Their characteristic tails, where bursts of star formation occur within compact clumps, provide a natural laboratory for investigating how this process shapes star formation in distinct physical environments.
In this work, we analyze jellyfish galaxies from four clusters observed by the James Webb Space Telescope: Abell 2744, Abell 370, MACS J0416.1--2403, and Abell S1063. We use a multi-band method based on contrast maps to detect star-forming regions, obtaining 867 clumps, the largest sample in JWST jellyfish galaxies to date. Using SED fitting with \textsc{bagpipes}, we analyze properties in clumps formed in the disk and in the tails. We also present their internal complexity, and observe the presence of single clumps and structures with multiple subclumps. Our results show that tail clumps are, on average, less massive and dense (a difference of 0.56 dex and 0.60 dex, respectively), bluer, and less affected by dust attenuation when compared to the disk clumps. The properties also vary as the galactocentric distance increases, especially stellar mass and dust attenuation. Among the tails, $\sim 20.5$\% exhibit age sequences consistent with the fireball model. We find a higher incidence of multiple-peaked clumps in the tails than in the disks, supporting the scenario of fragmentation caused by ram pressure stripping.

\end{abstract}


\section{Introduction} \label{sec:intro}
Galaxies in dense environments may experience gravitational and hydrodynamic interactions that can transform their structure and regulate their evolution. These changes can result from interactions with other galaxies, as in fly-bys and mergers \citep{moore1996, moore1998}, or can occur due to hydrodynamic effects, such as ram pressure stripping \citep[RPS,][]{gunn1972}. Stripping events occur when a galaxy moves at high relative velocity through the hot and dense intracluster medium (ICM), causing the removal of a substantial fraction of its interstellar medium (ISM), typically during the pericentric passage \citep{smith2010, rohr2023}. 

Galaxies that undergo the most extreme cases of RPS are known as jellyfish galaxies because they present tail-shaped structures of stripped ionized gas. Over the past few years, this type of galaxy has been identified and studied with different instruments, in the local Universe and in intermediate redshift clusters. At low redshift, studies based on integral-field spectroscopy, such as the GASP (GAs Stripping Phenomena in galaxies) survey \citep[][and references therein]{poggianti2017, poggianti2025}, have investigated the gas removal processes and their impact on stellar populations \citep{fritz2017, azevedo2023, lassen2026}. Complementary studies based on multiband 
imaging have explored the morphological and star-forming 
properties of jellyfish galaxies in nearby clusters 
\citep{gondhalekar2024}.

At intermediate redshift ($0.2 \lesssim z \lesssim 0.9$), several jellyfish candidates have been reported in studies with the Hubble Space Telescope (HST)\citep[e.g.,][]{cortese2007, ebeling2014, rawle2014, owers2012, mcpartland2016, durret2021, roman2021}, and with HST and imaging from the James Webb Space Telescope (JWST) complemented by integral-field spectroscopy \citep[e.g.,][]{moretti2022, bellhouse2022, khoram2024, benotto2025, gibson2026}. At higher redshifts ($z>1$), evidence of ram-pressure stripping has been reported by \cite{xu2025, roberts2025}.

In addition to morphology, other properties of the galaxies are altered due to RPS, such as the star formation in both disk and tails \citep{vulcani2018}. In the tails, bursts of star formation occur in compact clumps \citep{poggianti2019, giunchi2023-1, giunchi2023-2}, which are usually part of larger structures known as star-forming complexes \citep{werle2024}. Some of these complexes are referred to as fireballs, in which stellar populations with a gradient of ages are expected to be linearly displaced \citep{kenney2014, giunchi2023-2}. 
Since most of the formation of new stars occurs in galactic disks, the ICM-exposed jellyfish tails can be seen as a laboratory for studying star formation in unusual regimes, as well as for investigating the interplay between the ICM and the ISM.

The stellar masses associated with structures in the tails vary depending on their classification, ranging from individual clumps to more massive star-forming complexes, with values between $10^{3.5}\,M_\odot$ and $10^{7}\,M_\odot$ \citep{werle2024}, and with ages that typically range from dozens of Myr up to a few hundred Myr \citep{werle2024, giunchi2025}. These young stellar systems can be found at large projected distances from the host galaxies, extending along the stripped tails to distances that can exceed $\sim$100 kpc from the galaxy center \citep{giunchi2023-2}. Although distributed over such large spatial scales, clumps are generally compact structures, with sizes up to a few hundred parsecs \citep{giunchi2023-1}. 

As the ISM gets stripped, it may undergo changes in its physical conditions because of turbulence \citep{li2023}, shock compression \citep{ignesti2026} and the mixing with the ICM \citep{franchetto2021, leekimm2022}, for example. This can lead to differences between the properties of clumps formed in the disk and those formed in the tail. Clumps at larger galactocentric distances tend to have younger stellar populations, are less massive, smaller in size and exhibit less dust attenuation \citep{bellhouse2019, poggianti2019, santhosh2026, werle2024}. However, tail and disk clumps are similar in scaling
relations such as $M_{gas} - M_\star$, $L_{H_\alpha} -\sigma$ and SFR $- M_{gas}$ \citep{poggianti2019}, indicating that, despite the distinct locations of the clumps, the physical conditions are not entirely different.

\vspace{0.3cm}

In a broader context, star-forming structures have been investigated across a wide range of galactic environments: nearby spiral galaxies \citep[e.g., LEGUS, PHANGS, and FEAST studies,][]{calzetti2015, schinnerer2019, pedrini2024}, interacting and merging galaxies, including those studied by the HiPEEC project \citep{adamo2020}
and in tidal tails \citep{elmegreen2021}.  
At higher redshifts, recent studies have investigated clump properties in gravitationally lensed systems in cluster fields \citep[e.g.,][]{claeyssens2025}, as well as in deep fields \citep[e.g.,][]{delavega2026}, covering different redshift intervals extending up to $z \sim 10$. In addition, individual high-redshift systems investigated include the Sunrise Arc at $z\sim6$ \citep{vanzella2023}, the Firefly Sparkle at $z=8.3$ \citep{mowla2024}, and the Cosmic Gems arc at $z\sim9.6$ \citep{adamo2024, messa2026}, for example.

All these studies encompass a variety of structures, including individual star clusters, young massive clusters (YMCs), compact stellar associations, and larger star-forming clumps. However, the physical scales of these structures depend not only on their nature but also on the spatial resolution of the observations. As the physical resolution decreases, the ability to distinguish individual star-forming regions becomes more limited: studies without gravitational lenses tend to underestimate or blend structures, overestimating the actual sizes and masses of clumps \citep{messa2024}.

The processes that galaxies undergo also play a decisive role in the properties of the clumps. \cite{adamo2020} have identified lower-mass star clusters in the outer regions and tidal tails of merging galaxies, when compared with disk star-forming regions.
These regions may also have complex structures. In their study of clumps in lensed galaxies in the Abell 2744 cluster field, \cite{claeyssens2025} points to the presence of structures with multiple subclumps, appearing as two or more bright peaks in the same region; however, since these are unresolved structures, these peaks are sometimes blended and nearly indistinguishable. 

All these differences highlight the importance of considering both the physical environment and the spatial scales probed when comparing star-forming structures across different galactic populations. Therefore, studying clumps in jellyfish galaxies allows us to better understand how star formation occurs in different contexts. In this work we aim to expand the characterization of clump populations formed in jellyfish galaxies to the intermediate redshift regime.

Since studies involving clumps in the tails of jellyfish galaxies have been carried out at low redshifts (GASP sample), it is necessary to expand this type of study to intermediate redshifts. And as the internal morphological diversity of clumps still remains unclear, characterizing these composite structures can provide important information about their survival timescales, fragmentation processes and long-term evolution. In this study, we investigate jellyfish candidates in four galaxy clusters observed by HST and JWST, with redshifts in the range of $0.3 \leqslant z \leqslant 0.4$: Abell 2744, Abell 370, MACS J0416.1--2403, and Abell S1063. We present a detailed investigation of the physical properties of the clump populations formed in these galaxies. Using data from the HST Frontier Fields \citep{lotz2017}, UNCOVER \citep{weaver2024, bezanson2024}, MegaScience \citep{suess2024}, CANUCS \citep{sarrouh2026}, and GLIMPSE \citep{atek2025} programmes, we use a multi-band method based on contrast maps to detect star-forming regions, obtaining the largest sample of clumps in JWST jellyfish galaxies to date. We then perform spectral energy distribution (SED) fitting to derive their individual properties such as age, stellar mass, and metallicity, and compare disk and tails populations. We also perform a morphological analysis of star-forming complexes with single and multiple bright peaks. 

This work is divided into the following sections: Section \ref{sec:data} presents the data used, how the jellyfish galaxies were selected, and their location in phase space. Section \ref{sec:methods} describes the methods for detecting clumps (Section \ref{subsec:detection}) and the parameters used in SED fitting (Section \ref{subsec:sed}). In Section 4, we show the results regarding the physical (Section \ref{subsec:properties}) and morphological (Section \ref{subsec:morphology}) properties of these regions. Finally, the discussion and conclusions are presented in Sections \ref{sec:discussion} and \ref{sec:conclusions}.

\section{Data}
\label{sec:data}

We use data from the HST Frontier Fields, UNCOVER, MegaScience, CANUCS and GLIMPSE programmes to study jellyfish galaxies in four clusters: Abell 2744, Abell 370, MACS 0416 (MACS J0416.1--2403), and Abell S1063. Some important properties of these clusters are listed in Table \ref{tab:clusters}. The available filters are from JWST/NIRCam and HST used for each cluster are in the Table \ref{tab:filters_clusters}. 

We used the empirical PSFs provided by these programmes for the clusters Abell 2744, Abell 370, and MACS 0416. They were not available for Abell S1063, so we created our own PSFs for this field by selecting isolated, unsaturated stars and performing re-centering, normalization, and median stacking. 

\begin{figure*}
    \centering
    \includegraphics[width=\textwidth]{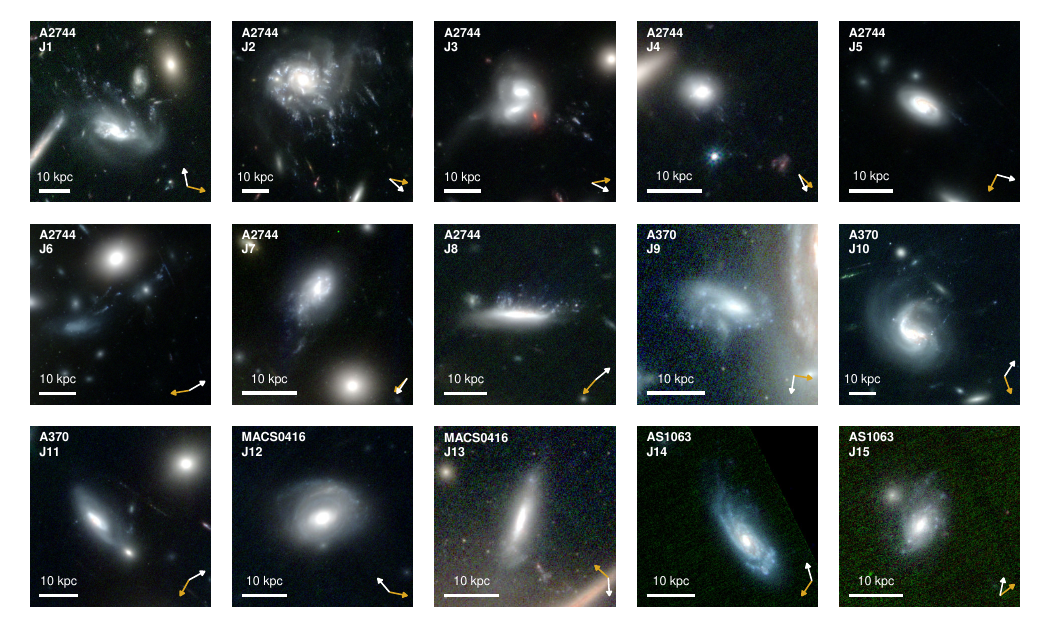}
    \caption{The sample of jellyfish galaxies analyzed in this study. The RGB images were constructed using the F090W (B), F115W (G), and F200W (R) filters. The white bar indicates a scale of 10 kpc. The white arrow indicates the direction of the tails of galaxies, determined by measuring the direction of each tail clump relative to the central clump and averaging the positions to establish an average tail direction. The yellow arrow indicates the direction of the cluster center.}
    \label{fig:jellyfish_sample}
\end{figure*}

Our sample consists of 15 galaxies that have already been classified in the literature  as jellyfish candidates in these clusters in other studies. Table \ref{tab:jellyfish_all} presents the basic information for this sample, and a detailed description of the galaxies and their clusters is provided in the following subsections. In Figure \ref{fig:jellyfish_sample}, the galaxies are presented in RGB images. Because many of these galaxies appear in the literature with their own names, for simplification we adopt the naming scheme listed in Table~\ref{tab:jellyfish_all}.
The locations of the galaxies within their respective clusters can be seen in Figure \ref{fig:loc} in the Appendix \ref{sec:appendix}, as well as the location of the BCGs (Brightest Cluster Galaxies) and the cluster centers.

There are other galaxies in Abell 2744 and Abell 370 also identified as RPS candidate, with the presence of gaseous tails confirmed by \cite{moretti2022} using MUSE observations. However, these stripped tails are not visible in the HST/JWST filters and since our focus is on the photometry of the clumps, they were not considered in this study.

\begin{table*}[ht]
    \centering
    \small
    \setlength{\tabcolsep}{2.5pt}
    \caption{Properties of the galaxy clusters and their associated observing programs.}
    \label{tab:clusters}
    \begin{tabular}{lcccccl}
    \toprule
        Cluster & RA (J2000) & Dec (J2000) & $z$ & $R_{200}$ (Mpc) & $\sigma$ (km\,s$^{-1}$) & Observing programs \\
    \midrule
        Abell 2744          & 00:14:20 & -30:23:19 & 0.308 & $2.40^{a}$ & $1767^{a}$ & HST Frontier Fields, UNCOVER, MegaScience \\
        Abell 370           & 02:39:53 & -01:34:38 & 0.373 & $2.57^{b}$ & $1263^{b}$ & HST Frontier Fields, CANUCS \\
        MACS J0416.1$-$2403 & 04:16:09 & -24:04:21 & 0.397 & $1.82^{c}$ & $996^{c}$ & HST Frontier Fields, CANUCS \\
        Abell S1063         & 22:49:17 & -44:32:43 & 0.348 & $2.70^{d}$ & $1380^{e}$ & HST Frontier Fields, GLIMPSE \\
    \bottomrule
    \end{tabular}

\begin{flushleft}
\textbf{Notes.}
$^{a}$ \cite{boschin2006}; 
$^{b}$ \cite{lah2009};
$^{c}$ \cite{Balestra2016};
$^{d}$ \cite{sartoris2020};
$^{e}$ \cite{mercurio2021};
\end{flushleft}
\end{table*}

\begin{table*}[ht]
\centering
\caption{Imaging data used for each galaxy cluster.}
\label{tab:filters_clusters}
\begin{tabular}{l l}
\hline
Instrument & Filters \\
\hline
\multicolumn{2}{c}{\textbf{Abell 2744 $^{*}$}} \\
\hline
HST/ACS       & F435W, F606W, F814W \\
HST/WFC3-IR   & F105W, F125W, F140W, F160W \\
JWST/NIRCam   & F070W, F090W, F115W, F140M, F150W, F162M, F182M, F200W, F210M, F250M, \\
              & F277W, F300M, F335M, F356W, F360M, F410M, F430M, F444W, F460M, F480M \\
\hline
\multicolumn{2}{c}{\textbf{Abell 370}} \\
\hline
HST/ACS       & F435W, F475W, F606W, F625W, F814W \\
HST/WFC3-IR   & F105W, F110W, F125W, F140W, F160W \\
JWST/NIRCam   & F090W, F115W, F150W, F200W, F277W, F356W, F444W \\
\hline
\multicolumn{2}{c}{\textbf{MACS J0416.1$-$2403}} \\
\hline
HST/ACS       & F435W, F606W, F814W \\
HST/WFC3-IR   & F105W, F110W, F125W, F140W, F160W \\
JWST/NIRCam   & F090W, F115W, F150W, F200W, F277W, F356W, F410M, F444W \\
\hline
\multicolumn{2}{c}{\textbf{Abell S1063}} \\
\hline
HST/WFC3-IR   & F105W, F110W, F125W, F140W\\
JWST/NIRCam   & F090W, F115W, F150W, F200W, F250M, F300M, F410M, F444W \\
\hline
\end{tabular}

\vspace{0.3cm}
\begin{flushleft}
\footnotesize
$^{*}$ One of the galaxies in the Abell 2744 cluster (J8) has data only from JWST NIRCam.\\
\end{flushleft}

\end{table*}

\begin{table*}[ht]
\centering
\caption{Information about the sample of jellyfish galaxies: galaxy ID, coordinates, spectroscopic redshifts, first RPS identification, angular separation from the cluster center, and projected cluster-centric distance.}
\label{tab:jellyfish_all}
\begin{tabular}{l l l c l c c}
\hline
ID & RA (J2000) & DEC (J2000) & $z$ & RPS identification & $\theta$ (arcsec) $^{*}$ & $R_{\rm proj}$ (kpc) $^{*}$ \\
\hline
\multicolumn{7}{c}{\textbf{Abell 2744}} \\
\hline
J1  & 00:14:28.47 & -30:23:34.18 & 0.302 & Rawle et al. (2014)   & 103.9 & 486.5 \\
J2  & 00:14:26.50 & -30:23:44.90 & 0.303 & Owers et al. (2012)   & 76.7  & 358.8 \\
J3  & 00:14:25.65 & -30:24:12.85 & 0.297 & Owers et al. (2012)   & 65.2  & 305.4 \\
J4  & 00:14:24.95 & -30:23:07.09 & 0.296 & Moretti et al. (2022) & 76.6  & 358.8 \\
J5  & 00:14:19.36 & -30:23:26.99 & 0.293 & Moretti et al. (2022) & 37.7  & 176.6 \\
J6  & 00:14:19.92 & -30:23:58.93 & 0.292 & Moretti et al. (2022) & 10.2  & 47.7  \\
J7  & 00:14:16.63 & -30:23:03.18 & 0.295 & Owers et al. (2012)   & 77.8  & 364.3 \\
J8  & 00:14:08.88 & -30:21:06.56 & 0.303 & Suess et al. (2024)   & 231.6 & 1084.2 \\
\hline
\multicolumn{7}{c}{\textbf{Abell 370}} \\
\hline
J9  & 02:39:56.76 & -01:34:28.28 & 0.424 & Moretti et al. (2022) & 58.1 & 308.3 \\
J10 & 02:39:54.45 & -01:33:36.41 & 0.374 & Moretti et al. (2022) & 65.3 & 346.4 \\
J11 & 02:39:51.03 & -01:33:45.05 & 0.359 & Moretti et al. (2022) & 59.8 & 317.3 \\
\hline
\multicolumn{7}{c}{\textbf{MACS 0416}} \\
\hline
J12 & 04:16:09.96 & -24:04:16.40 & 0.399 & Durret et al. (2021) & 21.7 & 119.5 \\
J13 & 04:16:07.79 & -24:04:28.88 & 0.467 & Werle et al. (2025)  & 11.6 & 64.0  \\
\hline
\multicolumn{7}{c}{\textbf{Abell S1063}} \\
\hline
J14 & 22:48:40.15 & -44:30:50.26 & 0.352 & McPartland et al. (2016) & 73.4 & 372.8 \\
J15 & 22:48:48.89 & -44:32:32.27 & 0.355 & Durret et al. (2021) & 66.7 & 338.6 \\
\hline
\end{tabular}

\vspace{0.3cm}
\begin{flushleft}
\footnotesize
$^{*}$ Abell S1063 has a single dominant central BCG \citep{beauchesne2026}, used as center of the cluster. In cases of clusters with two BCGs, Abell 370 \citep{molnar2020} and MACS 0416, \citep{caminha2017}, we adopt the midpoint between them as the cluster center as in \cite{bellhouse2022}. Abell 2744 also have more than one BCG because it has a complex merger history involving three main substructures \citep{harvey2024}. Following \cite{bellhouse2022}, we adopt the southern BCG \citep{owers2011} as the cluster center because of previous HST and Chandra studies \citep{boschin2006}, for which this point is adopted.
\\
\end{flushleft}

\end{table*}

\vspace{0.3cm}

\subsection{Jellyfish galaxies of Abell 2744}

Jellyfish candidates in Abell 2744 (A2744; $z = 0.308$) have been previously identified and analyzed in several studies with HST and JWST imaging \citep{owers2012, rawle2014, suess2024, watson2025, benotto2025}, as well as MUSE and GMOS spectroscopy \citep{lee2022a, lee2022b, moretti2022, bellhouse2022, khoram2024, werle2025}. Of these, we selected 8 that have tails with visible clumps in the JWST images.

The most extreme cases of ram-pressure stripping in our sample are J1, J2, J3, and J8, which show prominent star formation in the stripped and long tails. J1 \citep{rawle2014, watson2024, suess2024, benotto2025}, an almost edge-on galaxy at $z=0.302$, exhibits long tails populated by multiple star-forming clumps. J2 \citep{owers2012, rawle2014, lee2022a, lee2022b, watson2024, bezanson2024, suess2024, benotto2025}, a face-on spiral at $z=0.303$, presents numerous star-forming knots in the disk and elongated star-forming complexes in its asymmetric tails. In addition to RPS, this system is interacting with a nearby galaxy, also producing a tidal tail \citep{watson2025}. This galaxy has an active galatic nucleus (AGN) \citep{owers2012}, and therefore its center was masked with a circle of 5 kpc in diameter before the clumps were identified and photometry was performed, a procedure also carried out in \cite{benotto2025}. J3 \citep{owers2012, rawle2014, benotto2025}, at $z=0.297$, shows a particularly complex morphology, being a merging system with a stripped tail. And J8 \citep{suess2024, benotto2025}, at $z=0.303$, is an edge-on jellyfish galaxy which also has multiple stripped tails. This galaxy is located outside the HST field of view and was identified only in the JWST images.

Other cases of strong RPS are represented by galaxies J6 and J7. J6 \citep{owers2012, moretti2022, bellhouse2022, khoram2024, benotto2025}, at $z=0.292$, is a disturbed galaxy with star-forming clumps distributed both in the disk and along its tails. Although considerably fainter, also contains clumps in the stripped material. It displays a clear separation between the stellar disk and the elongated tail. J7 \citep{owers2012, rawle2014, benotto2025}, at $z=0.295$, is a disturbed galaxy with star-forming clumps distributed both in the disk and along its tails.

With weak stripping signatures, JFG4 and J5 are also interesting cases. J4 \citep{moretti2022, bellhouse2022, khoram2024, werle2025, benotto2025}, an elliptical galaxy at $z=0.296$, presents short tails with little evidence of associated clumpy substructures. J5 \citep{moretti2022, bellhouse2022, khoram2024, werle2025, benotto2025}, a spiral galaxy at $z=0.293$, also shows a faint and short tail with little star formation.

\subsection{Jellyfish galaxies of Abell 370}

Previous studies of jellyfish galaxies in Abell 370 (A370; $z = 0.373$) \citep{moretti2022, bellhouse2022, khoram2024, werle2025} come from the sample of \cite{moretti2022}. Here, we selected three galaxies that contain star-forming clumps. J9 ($z=0.424$) and J10 ($z=0.374$) are the disturbed spiral galaxies with the more advanced stripping stage, presenting several clumps in their tails. And J11 ($z=0.359$) has a small tail and some faint clumps near the edge-on disk.

\subsection{Jellyfish galaxies of MACS 0416}

There are still not many studies on jellyfish galaxies in MACS J0416.1–2403 (hereafter MACS 0416; $z = 0.397$). J12 is a jellyfish galaxy candidate at $z=0.399$, identified by \cite{durret2021}, and shows a spiral arm that seems to be in the process of being stripped from the disk. And J13 ($z=0.467$) is a jellyfish candidate studied in \cite{werle2025}. It is an edge-on galaxy that, in JWST images, does not have a clearly defined tail, but it has clumpy structures outside the disk. It is located near a larger galaxy and may also be experiencing gravitational interactions.

\subsection{Jellyfish galaxies of Abell S1063}

There are two jellyfish galaxies in our sample in Abell\,S1063 (also known as RXC\,J2248.7$-$4431, $z = 0.348$).
J14 is an asymmetric spiral galaxy with clear signs of ram pressure stripping at $z=0.352$. It was identified by \cite{mcpartland2016, durret2021}. J15 ($z=0.355$) is also a disturbed spiral identified as jellyfish candidate by \cite{durret2021}. Although it has been classified as a jellyfish, it is also interacting with a neighboring galaxy, which may have contributed to its distorted shape.

\subsection{Distribution of galaxies in the phase-space diagram}

\begin{figure}[htbp]
    \centering
    \includegraphics[width=0.5\textwidth]{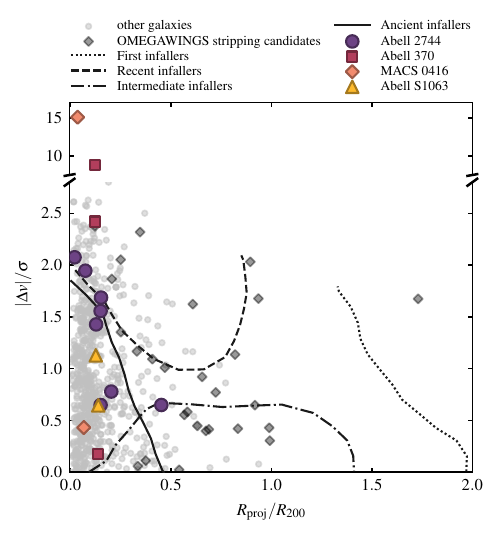}
    \caption{Projected phase-space diagram \citep{rhee2017} of the jellyfish galaxy candidates in the four galaxy clusters. The projected cluster-centric distance is normalized by $R_{200}$, while the line-of-sight velocity offset is normalized by the cluster velocity dispersion, $\Delta v/\sigma$. Jellyfish candidates in Abell 2744, Abell 370, MACS 0416, and Abell S1063 are shown in purple, magenta, orange, and yellow, respectively. The gray circles represent other galaxies in the four clusters with available spectroscopic redshifts, compiled from \cite{weaver2024, sarrouh2026, bradac2019}. The gray diamond-shaped dots are stripping candidates from OMEGAWINGS, with information about their origin clusters taken from \cite{moretti2017, tawfeek2022}. The first, recent, intermediate and ancient infaller regions are delimited by the dotted, dashed, dash-dotted and solid lines.}
    \label{fig:diagram}
\end{figure}

To better understand the accretion history of our sample, we use the projected phase-space diagram \citep{rhee2017}, that combines the line-of-sight velocity normalized by the cluster velocity dispersion (${\Delta v}/{\sigma}$) with the projected clustercentric distance normalized by the cluster virial radius ($R_{proj}/R_{200}$), shown in Figure \ref{fig:diagram}. the cluster velocity dispersion is $\Delta v/\sigma = [c (z - z_{cl})]/[(1+ z_{cl}) \sigma]$, where $c$ is the speed of light and $z_{cl}$ is the cluster redshift.

Because galaxies with different times since infall into the cluster occupy different locations in the
phase-space diagram, we identify the infalling groups following \cite{rhee2017}: the dotted, dashed, dash-dotted and solid lines delimit the first, recent, intermediate and ancient infaller regions, respectively. We also added some stripping candidates from OMEGAWINGS \citep[][diamond-shaped dots]{poggianti2016} and galaxies in the clusters that have cataloged spectroscopic redshifts (circles), for reference. 

The jellyfish galaxies in our sample (markers in purple, magenta, orange, and yellow) occupy a relatively concentrated region in the diagram, almost all concentrated within or near the ancient infaller region, indicating that they have experienced relatively long periods within the cluster, and prolonged exposure to environmental mechanisms including RPS. No galaxies in our sample are in the first infall region, and there are few in the recent and intermediate infall regions. Two galaxies that are very far from any infall group are J9 in Abell 370 and J13 in MACS 0416, that appear at high speeds, beyond the broken axis in the figure. Although both galaxies are located close to the centers of their respective clusters in projected distance, their redshifts differ substantially from those of the clusters, suggesting that they are not bound to them.

Our jellyfish galaxies also have small values of $R_{proj}/R_{200}$ when compared with the OMEGAWINGS stripping candidates. However, this difference may partly reflect the more restricted field of view of the observations, since most of these candidates were first identified using HST images, with the pointing towards the central part of these clusters, and were later observed again with the JWST. The comparison sample of other cluster galaxies with spectroscopic redshifts is also predominantly located at smaller projected cluster-centric distances, which is likely influenced by the spectroscopic coverage of the cluster fields, that is more complete in their central regions.  Additionally, projection effects may cause galaxies at different three-dimensional clustercentric distances to appear at similar projected distances. Therefore, the distribution shown here should not be interpreted as representative of the full galaxy population across the entire virial region.

\section{Sample Selection and SED Modeling} \label{sec:methods}

A variety of techniques for detection and photometry of star-forming regions have been explored in the literature. Some studies employ peak-based algorithms, such as {\sc DAOStarFinder} \citep{stetson1987} and similar tools, to identify local intensity maxima and then define circular apertures, particularly for objects with approximately circular morphologies, such as globular clusters \citep[e.g.,][]{thilker2022, maschmann2024}. Other works transform galaxy images to Fourier space and remove the low-frequency components (large-scale background) to identify only small-scale structures \citep{sattari2023, delavega2026} or create contrast images by applying a Gaussian smoothing filter and subtract it from the original image to reveal only the clumps \citep{kalita2025}. Also, recently one of the most common techniques used is \textsc{astrodendro} package \citep[e.g.,][]{werle2024, giunchi2023-1, giunchi2023-2, lassen2025}. This algorithm works with hierarchical segmentation, constructing a dendrogram that separates structures across different intensity levels, allowing larger structures to be decomposed into smaller components \citep{robitaille2019}. Other detection methods are commented in \cite{puskas2026}. Complementary segmentation approaches exploit the spectral information encoded in integral-field spectroscopic and multiband photometric data cubes to identify regions with coherent spectral properties \citep{deSouza2025CAPIVARA,deSouza2026SAGUI}.

In this study, we chose to develop a different method. Since clumps are complex structures with irregular shapes, sometimes featuring more than one bright peak, circular apertures might not be the most effective way of  deriving their fluxes. Furthermore, their morphology is wavelenght-dependent, so a detection method that combines multiple bands is useful. In the next subsection, we provide an overview of the detection method, the \textsc{folklore} package, and describe it in detail in Appendix \ref{sec:appendix_b} and in \cite{wille_folklore}. In the other subsection, we discuss the parameters used for SED fitting.

\subsection{Clump Detection and Sample Selection} \label{subsec:detection}

We identified the clumps using photometric data cubes constructed from the JWST/NIRCam short-wavelength observations (filters F070W, F090W, F115W, F140M, F150W, F162M, F182M, F200W and F210M, or those available within this range, depending on the cluster; see Table \ref{tab:filters_clusters}) with 0.020 arcsec/pixel. This choice was made because, in addition to clumps being more clearly visible with bluer filters, these filters also offer the highest spatial resolution. Furthermore, one of the galaxies in our sample (A2744-JFG8) is not covered by HST.

The input data comes from \textsc{lightstack} \citep{wille2026}, a Python package for combining standalone images into PSF-matched photometric data cubes. Then, \textsc{folklore} detection uses contrast maps constructed from background-subtracted images normalized by the local noise level. 
The candidate clumps are classified as belonging to the disk and belongs to outer regions. Once the clump detection is ready, the resulting footprints were propagated to the complete multiwavelength photometric data cubes, including both JWST and HST observations, which have been homogenized to a common pixel scale (0.040 arcsec/pixel) and astrometric reference frame. The photometry for each clump is performed using the footprints with local background subtraction.
Finally, the photometry was also corrected for the Milky Way dust extinction using \cite{sd2011} reddening values.

We emphasize that the spatial definition of our clumps is not necessarily identical to that adopted in studies that detect individual structures in specific filters, because here we combine the clump footprints identified in different filters. This may encompass a larger region, incorporating emission from stellar components that do not appear with the same intensity in all filters.

Initially, 1,141 clumps were identified in the 15 galaxies in the sample. Since several of the galaxies have nearby neighbors or background structures that may also have been classified as clumps, we applied filters to retain only the clumps from the target galaxies. We reject tail clumps whose RGB photometric colors, derived from the F115W-F090W (G-B) and F200W-F090W (R-B) indices, exceed the 90th (or 95th, for galaxies with fewer than 10 tail clumps) percentile of the tail distribution. These color cuts remove objects with anomalously red or green relative to the tail population, consistent with background galaxies or foreground contamination. In addition, a visual inspection of the remaining sample was subsequently performed to remove any residual contaminants not captured by the color criteria. Our final sample has a total of 867 clumps, with 430 clumps in the galactic disk and 437 in the tails. For comparison, we list catalog sizes for other clump population studies: \cite{giunchi2023-1, giunchi2023-2} identified 2,406 clumps in 6 GASP galaxies using only HST images, and \cite{benotto2025} has a sample of 205 clumps in jellyfish galaxies from Abell 2744 using HST and JWST data.

\subsection{SED Fitting Procedure} \label{subsec:sed}

Once we obtained the clump final catalog and their photometry, we applied the SED fitting code \textsc{bagpipes} (Bayesian Analysis of Galaxies for Physical Inference and Parameter EStimation by \citealt{carnall2018}) to derive physical properties. 

We adopt a delayed exponential SFH to model the star formation histories of our clumps, allowing for an initial increase in star formation activity followed by an exponential decline \citep{carnall2018, carnall2019}. We use initial mass function (IMF) by \cite{kroupa2001} and the simple stellar population (SSP) models of \cite{bc2003}.

\begin{figure*}[htbp]
    \centering
    \includegraphics[width=1.0\textwidth]{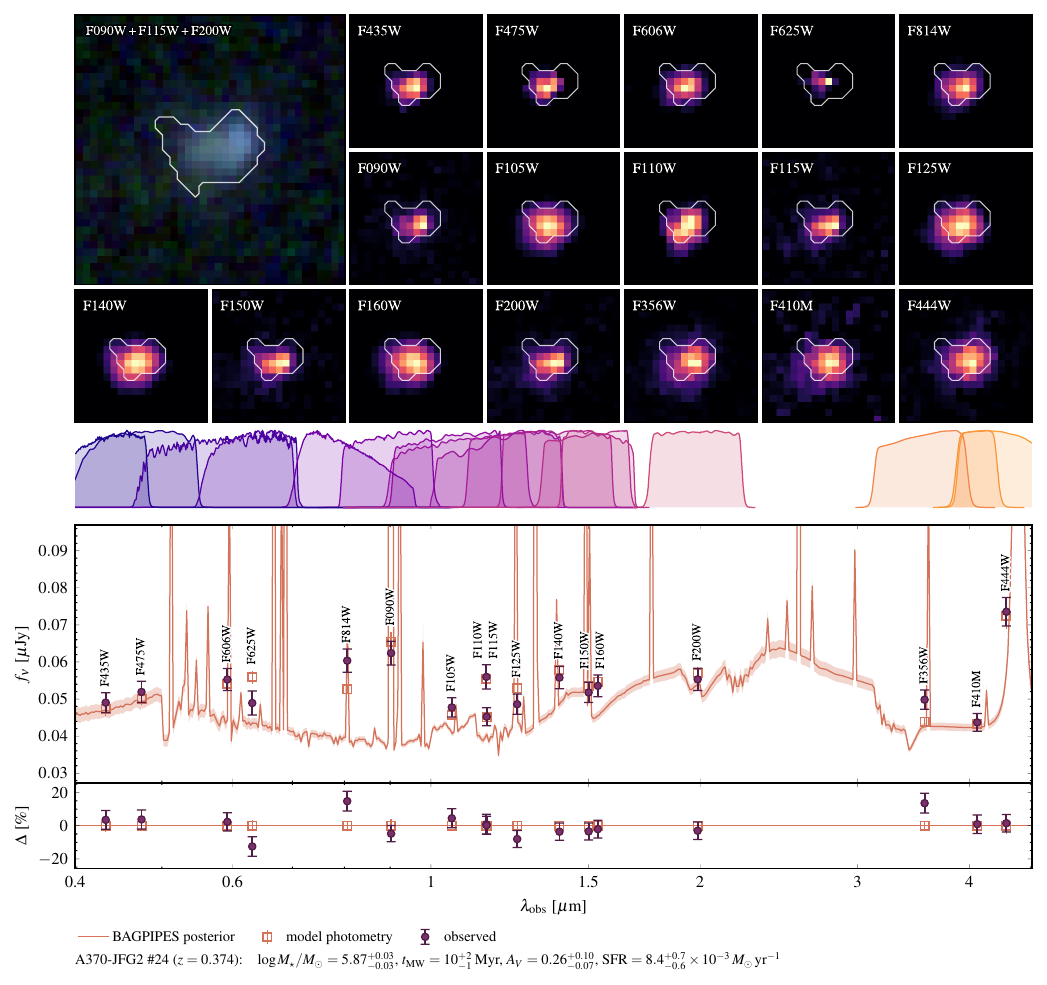}
    \caption{An example of SED fitting for a clump in the tail of the galaxy A370-J10. An RGB image (using the F090W (B), F115W (G), and F200W (R)) of the clump is shown in the upper-left corner. For this galaxy, 17 bands are available from HST and JWST filters. The clump can be seen in each of these bands at the top of the figure, already PSF-matched to the broadest filter, F444W, and with a common resolution of 0.040 arcsec/pixel. Below is the best fit produced by \textsc{bagpipes}, with the observed photometric points shown in purple circles and those predicted by the model in blue squares. In the bottom panel, we have the relative residuals, between the observed photometry and the model, in each band.}
    \label{fig:sed_example}
\end{figure*}

The free parameters of the delayed exponential SFH are age, star formation timescale $\tau$, stellar mass, metallicity, dust attenuation $A_V$, birth cloud factor and ionization parameter. We allow them to vary in the ranges specified in Table~\ref{tab:bagpipes_params}. The chosen ranges for ionization parameters, metallicity and $A_V$ follows \cite{werle2024}. About the ages, since is known that, in jellyfish tails, the ages of star-forming knots go from a few dozens to hundreds of Myr, we set the upper limit at 0.5 Gyr. And the mass limits were set to cover the possible range from small clumps in the tails to the most massive clumps formed in the disk. All probability distributions adopted for the free parameters are uniform, except for metallicity, which follows a Gaussian distribution. Figure \ref{fig:sed_example} shows an example of a fit produced for a clump in J10 in Abell 370.

For consistency and to test how sensitive our results are to the assumed SED fitting model, we refitted the full sample with two other parametrisations. The first keeps the delayed-$\tau$ form but uses a log-uniform prior on $\tau$ ($10^{-3}$–500 Myr). The second is a single instantaneous burst with age between 0 and 500 Myr. All other parameters and priors were kept the same. Both alternatives favour SFHs in which almost all the stellar mass formed in an early episode. The SFR averaged over the last 100 Myr then becomes very low for a large fraction of the clumps (median $\log\,\mathrm{SFR} \approx -12$ for disk clumps with the log-uniform prior, and zero for the burst). This is inconsistent with young regions of star formation. The log-uniform prior puts most of its weight on very short timescales, so in this case the posteriors mostly reflect the prior rather than the data. We therefore adopt the uniform-$\tau$ delayed model as our final model.

\begin{table}
\centering
\caption{Parameters used for SED fitting with \textsc{bagpipes}.}
\label{tab:bagpipes_params}
\begin{tabular}{lll}
\hline
Parameter & Value & Prior \\
\hline
\multicolumn{3}{c}{\textbf{Redshift}} \\
\hline
$z$ & fixed & Spectroscopic \\
\hline
\multicolumn{3}{c}{\textbf{Delayed exponential SFH}} \\
\hline
Age & varied & $[0.0, 0.5]$ Gyr \\
$\tau$ & varied & $[0.001, 0.5]$ Gyr \\
Mass formed & varied & $[10^3, 10^{9}]\ \mathrm{M_\odot}$ \\
Metallicity & varied & $\mathcal{N}(\mathrm{Z_\odot},\, 0.25\,\mathrm{Z_\odot})$ \\
\hline
\multicolumn{3}{c}{\textbf{Dust}} \\
\hline
Extinction curve & fixed & \parbox[t]{2.8cm}{\raggedright MW, $R_V = 3.1$ \citep{cardelli1989}\strut} \\
$A_V$ (old stars, $>20$ Myr) & varied & $[0,\, 1.25]$ mag \\
$\eta$ (birth cloud factor) & varied & $[1,\, 2.5]$ \\
\hline
\multicolumn{3}{c}{\textbf{Nebular}} \\
\hline
Ionization parameter, $\log\mathcal{U}$ & varied & $[-3.5, -2.0]$ \\
\hline
\multicolumn{3}{c}{\textbf{Fixed assumptions}} \\
\hline
IMF & fixed & \cite{kroupa2001} \\
SSP models & fixed & \parbox[t]{2.8cm}{\raggedright \cite{bc2003}\strut} \\
\hline
\end{tabular}
\end{table}

\section{Results} \label{sec:results}

In this section, we present the results regarding the physical and morphological properties of the clumps, focusing on comparing between the clumps in the disk and those in the tail.

\subsection{Physical properties of tail and disk clumps} \label{subsec:properties}

\begin{figure*}[htbp]
    \centering
    \includegraphics[width=1.0\textwidth]{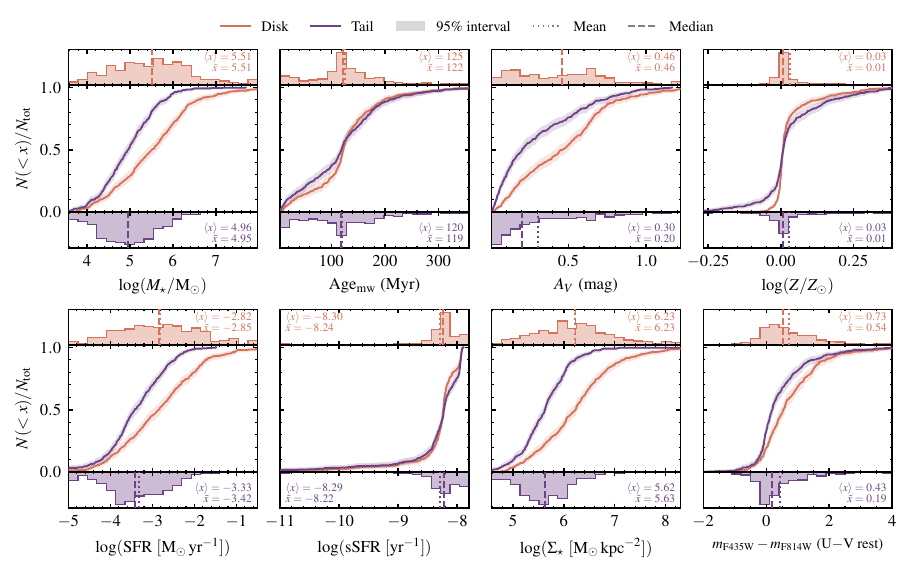}
    \caption{These panels show six properties derived from the SED fitting: mass, age, dust attenuation, metallicity, star formation rate, and specific star formation rate. The other two properties are surface mass density, calculated using the area in kpc$^{2}$ from the clump detection pipeline, and the F435W - F814W color (corresponding to U-V rest), which also comes from the detection pipeline, from the photometry step. In the center of the panels, we have the CDFs for the tail (purple) and the disk (orange) clumps, and above and below are the histograms showing the distributions, with the mean marked by the dotted line and the median marked by the dashed line. The light-colored area around the lines represents the 95\% binomial confidence interval. It is important to note that no data is available for the Abell S1063 cluster in the filters F435W and F814W, so color panel shows only the clumps of jellyfish galaxies from the other three clusters.}
    \label{fig:hists}
\end{figure*}

The results of the SED fitting involve physical properties such as mass, mass-weighted age, dust extinction, metallicity, star formation rate, and specific star formation rate. Figure \ref{fig:hists} shows the cumulative distribution functions (CDFs) and histograms of these properties, as well as surface mass density and U-V color, distinguishing between the clumps in the disk (in orange) and those in the tail (in purple). The dotted lines in the histograms show the average values for each population. From these, we observe   that there is a slight difference between tail clumps and disk clumps, with the greatest distinction in certain properties (mainly mass, surface mass density and $A_V$): clumps in the tail have a median mass of $10^{4.95} \mathrm{M_\odot}$ and a density of $10^{5.63}\mathrm{M_\odot}/\mathrm{kpc}^2$, while those in the disk have a mass of $10^{5.51} \mathrm{M_\odot}$ and a density of $10^{6.23}\mathrm{M_\odot}/\mathrm{kpc}^2$ (i.e., a difference of 0.56\, dex and 0.60\,dex, respectively). The dust attenuation also varies, with a value of 0.20 for clumps in the tail and 0.46 for clumps within the galactic disk. Therefore, tail clumps are, on average, less massive, less dense, and bluer than disk clumps. They also contain less dust. The ages and specific star formation rates are similar between the two populations, as is their metallicity. We note that in our tests with the tau log-uniform and burst models, these characteristics remain the same. With either alternative model, tail clumps remain less massive (by $\sim$ 0.6 dex), have lower stellar mass surface densities ($\sim$ 0.6 dex) and are less attenuated (median $A_V \approx 0.2$ vs. 0.5 mag) than disk clumps. In the adopted model, the clumps in the disk are slightly older, but the difference is very small (about 4 Myr, considering the median). In the other models, these clumps remain older, but their ages increase considerably (median 185 and 210 Myr, against 122 Myr in the final model), while tail ages barely change (104–119 Myr).

\begin{figure*}[htbp]
    \centering
    \includegraphics[width=1.0\textwidth]{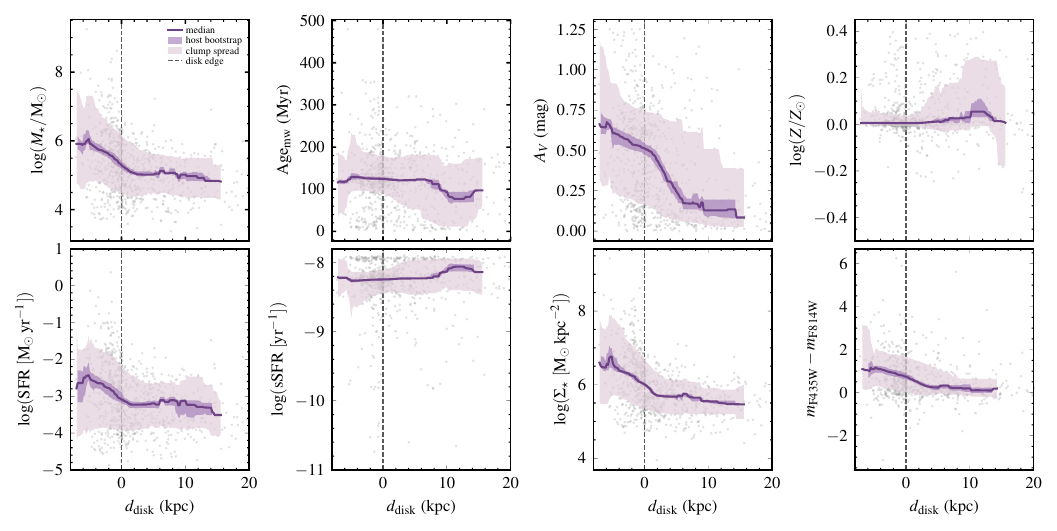}
    \caption{Profiles for the same properties shown in the Figure \ref{fig:hists}. The light gray dots are the individual clumps, regardless of whether they are in the disk or the tail. The purple line represents a kernel-weighted median. The light area, the clump spread, represents the 16th and 84th weighted percentiles of the same distribution used for the median. And the darker area is the host bootstrap, which measures how much the median would change if the sample included different galaxies. The vertical dotted line at $d_{disk}$ = 0 marks the edge of the disk. It is important to note that no data is available for the Abell S1063 cluster in the filters F435W and F814W, so color panel shows only the clumps of jellyfish galaxies from the other three clusters. Also note that the sSFR distribution has an upper limit at $\log\,\mathrm{sSFR} \approx -8$. This follows from averaging the SFR over the last 100 Myr: a clump that formed all its stellar mass within this interval has $\mathrm{sSFR} \simeq 1/(100,\mathrm{Myr})$, so clumps younger than  $\sim$ 100 Myr pile up at this value.}
    \label{fig:radial-profiles}
\end{figure*}

To better understand how the characteristics of the clumps evolve with galactocentric distance, we investigated the radial profiles shown in Figure \ref{fig:radial-profiles}. We calculated the projected distance between each clump and the edge of its host galaxy's disk. For each physical property, a profile was calculated representing a spatially smoothed, weighted median, in which each clump is assigned a Gaussian weight based on distance, $\mathrm{exp} [-(x - x_{0})^2/2h^2]$, where $h = 1.8$ kpc. The $ x_{0}$ positions are distributed between -8 and +26 kpc. Clumps more than $3h$ from $x_{0}$ are assigned a weight of zero. A point is calculated only if 5 or more galaxies contribute, which is why the curve ends near +16 kpc. To prevent galaxies with a larger number of clumps from dominating the result, we applied host-balanced weighting.

As the galactocentric distance increases, mass, age, dust extinction, surface mass density, SFR and color index of the clumps decrease. The specific star formation rate and metallicity remains practically the same, with a slight increase in the clumps farther from the disk. This is discussed further in Section \ref{subsec:trends_properties}.

\begin{figure}[htbp]
    \centering
    \includegraphics[width=0.5\textwidth]{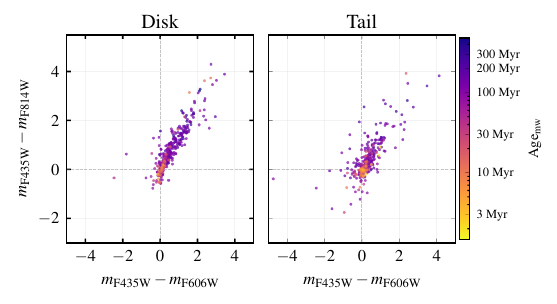}
    \caption{In this diagram, we use the U-B and U-V colors to understand the distribution of the clumps. In the left panel, clumps from the disk; in the right panel, clumps from the tail. They have been color-coded by age. It is important to note that no data is available for the Abell S1063 cluster in these filters, so this diagram shows only the clumps of jellyfish galaxies from the other three clusters.}
    \label{fig:cc-clusters}
\end{figure}

We also look at color-color plots (Figure \ref{fig:cc-clusters}) to investigate changes in the disk and tail populations. Colors are in the observed-frame filters F435W, F606W, F814W, which correspond approximately to rest-frame U, B and V at $z$ between 0.3 and 0.4. In the diagrams shown in Figure \ref{fig:cc-clusters}, we can see that the distribution of the clumps in the tail and the disk are slightly different. The disk clumps follow a relatively narrow color–color sequence, while the tail clumps show a broader distribution around the same locus. It is also evident that the younger clumps (yellow and pink points) accumulate at the same spot.

\subsection{Internal complexity of clumps} \label{subsec:morphology}

In addition to the physical properties of the clumps, we also analyzed certain aspects of their morphology. First, in terms of size, the clumps in the tail and the disk are quite similar, with major semi-axes with a median value of $\sim$ 0.33 kpc and the minor semi-axis with $\sim$ 0.23 kpc. These sizes were measured by fitting an ellipse to the footprints of the detected clumps.

The second thing we investigated is the presence of multiple bright peaks within a single structure. Most clumps have a single peak, but some are complex structures with two or more subclumps, when viewed through bluer filters. This distinction does not appear in the images reprojected to the pixel scale of the JWST/NIRCam long-wavelength filters and PSF-matched to the F444W filter; therefore, it is not possible to perform analyses that separate the subclumps if such analyses depend on this homogenization process (e.g., SED fitting and color calculation). 

\begin{figure}[htbp]
    \centering
    \includegraphics[width=0.38\textwidth]{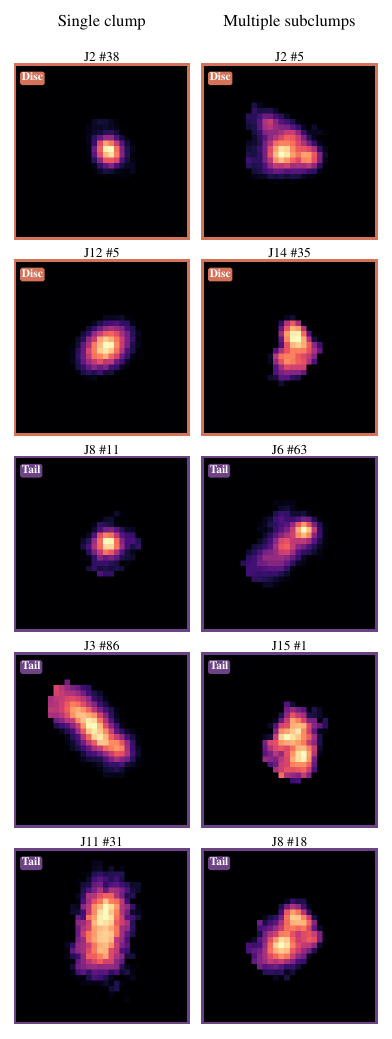}
    \caption{Examples of clumps with single and multiple peaks in the disks and tails of various galaxies in the sample. Here, the clumps are seen in the original resolution of the F090W filter.}
    \label{fig:clumps-multi}
\end{figure}

Using the native scale of the F090W filter without PSF matching, we show some examples of the diversity of clumps in Figure \ref{fig:clumps-multi}. The first row shows examples of single clumps, both in the tail and in the disk; the second row contains examples of regions with multiple subclumps in the disk; and the third row shows regions with multiple subclumps in the tail.

\begin{figure}[htbp]
    \centering
    \includegraphics[width=\columnwidth]{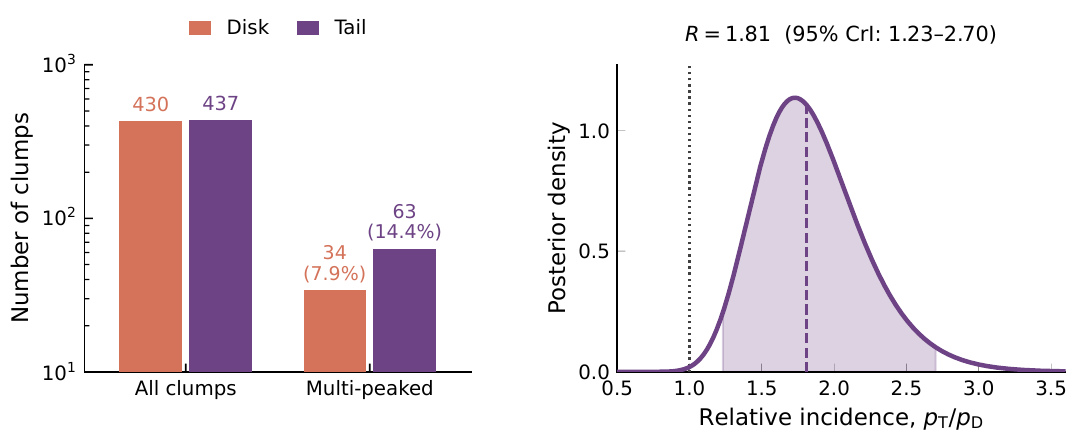}
    \caption{Number of clumps and relative incidence of multiple-peaked structures in the disks and tails. Left panel: observed counts of all clumps and those containing multiple subclumps. Right panel : posterior distribution of the relative incidence, $R=p_{\mathrm{T}}/p_{\mathrm{D}}$, under an independent binomial model with uniform priors. The shaded region denotes the central 95\% credible interval, the dashed line marks the posterior median, and the dotted line indicates equal incidence in both environments.}
    \label{fig:number-multiple}
\end{figure}

This classification was performed on the entire sample, first using automatic pre-classification, and then visually reviewed without prior knowledge of the region (disk or tail). The algorithm for identifying single or multiple peaks works by subtracting the local background and identifying the region containing the brightest pixel as the primary peak, and then searching for other local maxima—pixels brighter than their neighbors within a 3\,$\times$\,3 window. These candidates must have at least 25\% of the brightness of the primary peak and be more than 2 pixels away from other already accepted peaks, with a clear drop in brightness between them. Figure \ref{fig:number-multiple} shows the percentage of multiple clumps out of the total, separated by disk and tail regions. About 8\% of the clumps in the disks are multiple, and in the tails, this percentage is higher, reaching more than 14\%.

\begin{figure}[htbp]
    \centering
    \includegraphics[width=\columnwidth]{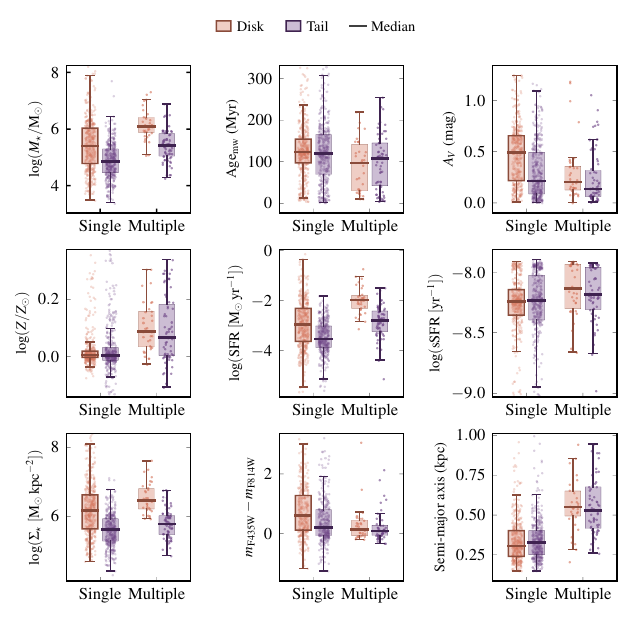}
    \caption{Box plots for different properties of the clumps, distinguishing between multiple and single clumps. As in the other figures, disk clumps are in orange and tail clumps in purple. Boxes span the 25th–75th percentiles, with the median marked by the horizontal line. Individual clumps are shown as points. Whiskers extend to 1.5 times the interquartile range and the y-axis limits were adjusted to the whiskers, with an 8\% margin, for better visualization. So few outlier points fall outside the panels.}
    \label{fig:boxplot-multi}
\end{figure}

It is also possible to compare the type of structure (multiple or single) with the general properties resulting from the SED fitting. Figure \ref{fig:boxplot-multi} reveals some differences between star-forming regions with single and multiple subclumps. Clumps with multiple bright peaks tend to be $\sim$\,1.6$\times$ larger (as expected), 4-5 times more massive, $\sim$\,10-20\% younger, and their sSFR values may be up to 30\% higher. 

\section{Discussion} \label{sec:discussion}

\subsection{Trends in the properties of clumps}
\label{subsec:trends_properties}

There are still few studies that specifically analyze clumps in jellyfish galaxies; some notable examples include \cite{giunchi2023-1, giunchi2023-2, werle2024}, which use a sample of six GASP galaxies that were also observed through five HST filters. \cite{poggianti2019} studied clumps using part of the GASP sample, with MUSE data. And at intermediate redshifts, \cite{benotto2025} studies the jellyfish galaxies in the Abell 2744 cluster, although with a greater focus on PAH emission; albeit, presenting relevant properties of the clumps.

The physical properties of the star-forming clumps in our sample show  trends consistent with these previous studies. \cite{werle2024} and \cite{benotto2025} found that clumps and star-forming complexes farther from the galaxy center tend to have younger stellar populations. Lower dust attenuation is also observed at larger galactocentric distances \citep{poggianti2019, werle2024, santhosh2026}. \cite{poggianti2019} also finds lower SFR in tail clumps than in disk clumps. The results in our study, shown in Figures \ref{fig:hists} and \ref{fig:radial-profiles}, also exhibit these characteristics. 

Another interesting point is that we show  that 95\% of the tail clumps have $\log(M_\star/M_\odot) < 6.0$, whereas for the disk clumps the 95th percentile is at $\log(M_\star/M_\odot) \approx 7.1$ (first panel in Figure \ref{fig:hists}). This is consistent with \cite{giunchi2025}. Exposure to the ICM and the lower-density, lower-pressure environment in the tails apparently prevents the formation of very massive clumps. There is also a difference in surface mass density: the clumps in the tail are less dense (Figure \ref{fig:hists}). However, when compared to star-forming regions in other environments, both the tail clumps (median of $4.3 \times 10^5\ \mathrm{M_\odot/kpc^2}$) and those in the disk ($1.7 \times 10^6\ \mathrm{M_\odot/kpc^2}$), are below the typical density of high-redshift super-star-forming clumps and clumps in local mergers by $\sim 1.7–2.7$ dex \citep[e.g.,][]{mandelker2017, elmegreen2021}, for example. In these cases, environmental characteristics, such as a higher fraction of available gas and high turbulence, promote the fragmentation of larger, denser clumps. And if we compare the surface density mass of our sample with that of star clusters in nearby galaxies, also lower by $\sim$ 2 dex, but in this case the offset is driven by the difference in physical scale, because star clusters are much more compact structures, with radii of just a few pc \citep[e.g.,][]{ryon2017}. This is also consistent with the findings of \cite{werle2024}.

The sizes measured for our clumps differ from those reported by \cite{giunchi2023-1}, who found median sizes ranging from 180 to 223 pc for H$\alpha$- and UV- resolved clumps in tails, disk and extraplanar regions, while our median size for the major and minor semi-major axis are about 330 and 230 pc, respectively, with little difference between the disk and tail clumps. Some methodological differences may contribute to this discrepancy. First, rhe definition of clump size is different. While we use ellipses fitted to the clumps’ footprints and measure the semi-axes, they define the size as $2r_core,corr$, which is determined by the flux distribution of the
clump and PSF-corrected. Also, the physical resolution of our observations at ($z\sim$0.3) is lower than that of the HST observations of the GASP galaxies in low redshifts, which limits our ability to distinguish closely spaced structures. Finally, \cite{giunchi2023-1} identified clumps using \textsc{astrodendro} in individual filters, including H$\alpha$-sensitive imaging (F680N filter), whereas our footprints combine the segmentation masks obtained in multiple NIRCam short-wavelength filters. Our approach may therefore encompass more extended regions and include emission from multiple stellar components. Despite this, the sizes observed fall within the range of a few dozen to a few hundred pc, which is what is expected for clumps in various environments, not limited to jellyfish galaxies \citep[e.g.,][]{poggianti2019, giunchi2023-1, mestric2022, claeyssens2025}.

These differences in source definition may also affect the stellar populations sampled by the SED fitting. Although the range of plausible ages is consistent with our results (from a few dozens to a few hundreds of Myr), the median ages inferred for our clumps are generally older than the median ages reported by \cite{werle2024} for their H$\alpha$- and UV-selected clumps and by \cite{benotto2025} for their F070W-selected clumps (also using \textsc{astrodendro}). The median age of our tail clumps is 119 Myr and for the disk clumps is 122 Myr, whereas in the aforementioned studies, that value is less than 100 Myr. However, in addition to the differences in source selection and spatial scale, other differences are in the parameters chosen for SED fitting, particularly with regard to \cite{benotto2025}, who chose broader priors for metallicity, $A_V$, and $\tau$, because they were studying regions including the individual clumps and larger areas in the disk defined through Voronoi binning \citep{cappellari2003}. 

However, since our selection and SED fitting process are closer to those used by \cite{werle2024}, we conducted a test by selecting one of the GASP galaxies they studied and repeating our entire methodology to compare values. The median age for tail clumps in this test was 30 Myr, which is identical, within uncertainties, to the median of 27 found in their study for UV-clumps. Therefore, we consider our methodology and results for our sample of galaxies to be robust. This test is described in detail in Appendix \ref{sec:appendix_c}. And even with such a young median age, the authors also point out that the star-forming complexes studied by also contain older stellar populations, with ages exceeding 300 Myr in some cases, so the median ages found in our study are still appropriate.

Regarding the results on metallicity, \cite{bellhouse2019} and \cite{khoram2024} show, with MUSE data, that the metallicity of the gas in the tails of galaxies in Abell 2744 and Abell 370, is lower than in the disk. \citep{franchetto2021} also shows this decrease in metallicity, which they attribute to mixing between the ISM and the ICM. Our results show an increase in the metallicity of the clumps in the outer regions of the tail. We note that this contrasts with the gas-phase metallicity reported in the literature, and that stellar metallicity derived from SED fitting is subject to larger uncertainties, given the coarse metallicity grid available. Therefore, it is difficult to make a more direct comparison.

Given these caveats, we conclude that our population of clumps has characteristics that are consistent with those found in previous studies.

\subsection{Fireball configuration} 

A spatial age sequence along the tails of jellyfish galaxies is expected in the fireball scenario. Gas clouds accelerated by ram pressure form younger stellar associations, but as they decouple from the gas, further from the cloud the stellar populations are slightly older \citep{fumagalli2011}. This creates a gradient of ages in the clumps. Previous studies have reported observational signatures consistent with this scenario. For example, in the Virgo cluster, the knots and filaments in IC 3418 become bluer with increasing distance from the galaxy \citep{fumagalli2011}, a trend that was also observed in our sample (see the last panel of Figure \ref{fig:radial-profiles}). \cite{kenney2014} also studied IC 3418 and presented this age gradient as a prediction, emphasizing the need for more observations to confirm it. 

More recently, \cite{gullieuszik2023, giunchi2023-2} found spatial offsets between H$\alpha$- and UV-clumps within larger star-forming complexes, illustrating a nested hierarchy of star-forming structures. Although these results support the possibility of spatially ordered stellar populations, they do not directly establish an age gradient between individual clumps along the tails. In addition, the preferential spatial direction is not observed in all complexes. The authors attribute this result, in part, to projection effects. Another relevant work is \cite{benotto2025}, which conclude that clumps located farther from the galaxy are younger than those near the disk, and show age maps (see their Figure 9) with an age gradient appearing in some tails of jellyfish galaxies, supporting the fireball model. They also find that older clump associations have less pronounced fireball effects.

\begin{figure}[htbp]
    \centering
    \includegraphics[width=0.49\textwidth]{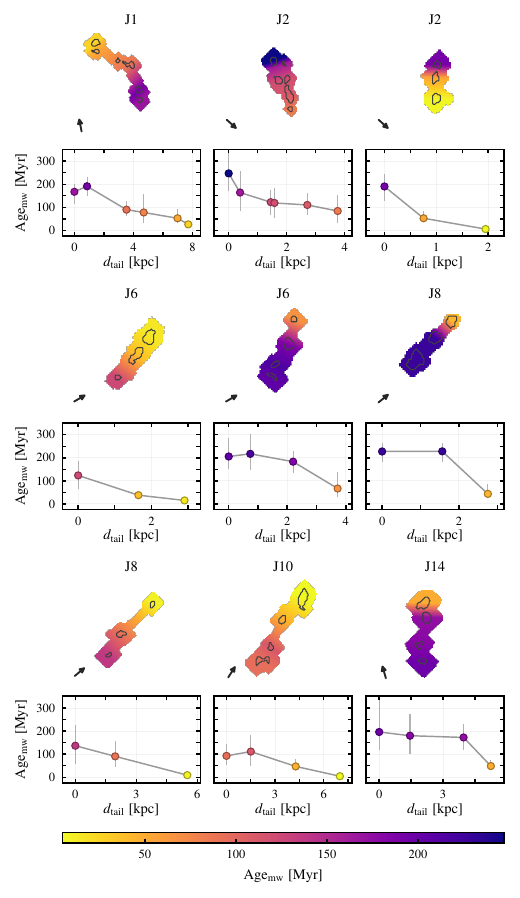}
    \caption{Mass-weighted age gradients along nine tails of six jellyfish galaxies (J1, J2, J6, J8, J10 and J14). These are the examples in which the age gradient is most clearly evident in our sample. Top panels: tail regions colored by stellar age. The ages are measured for the individual clumps (outlined in grey) via SED fitting. The tail footprint is obtained by dilating the clump segments within a corridor that follows the chain of tail clumps. Outside the clumps, the color is a linear interpolation of the clump ages as a function of their projected position along the principal axis of the tail (from a PCA of the clump centroids). Please note that the map does not show any SED information outside the clumps; it is intended only for better visualization. In black, arrows indicate the direction of the ram pressure stripping in each galaxy, as also shown in Figure \ref{fig:jellyfish_sample}. Bottom panels: mass-weighted age of each clump as a function of its projected distance along the tail axis, measured from the clump closest to the stellar disk.}
    \label{fig:age-grad}
\end{figure}

In our sample, we investigated the ages, based on the results derived from the SED fitting of individual clumps, and found nine examples of tails with a well-defined age gradient, shown in Figure \ref{fig:age-grad}. This represents about 20.5\% of the entire sample, which consists of 44 tails with enough clumps to be clearly defined. 
The older clumps are closer to the galactic disk and, as the distance increases, the following clumps show progressively younger ages. However, it is important to note that this result does not appear clearly in all the tails in the sample. According to the argument put forward by \cite{giunchi2023-2}, one must take into account that there are projection effects, and we also highlight that some of the galaxies in our sample are also involved in gravitational interaction processes, so ram-pressure stripping is not the only mechanism acting on them. Despite this, our results appear to provide additional observational evidence consistent with the fireball model.

\subsection{Multiple subclumps and the fragmentation scenario}

Star-forming structures exhibit morphological diversity across different environments and scales, and the presence of multiple bright peaks is an observational feature found in various contexts, such as in simulated high-$z$ galaxy giant clumps \citep[e.g.,] []{faure2021}, in clumps within lensed galaxies \citep[e.g.,][]{claeyssens2025}, and in compact star associations in nearby galaxies \citep[e.g.,][]{krumholz2019}. This is consistent with a hierarchical organization of star-forming structures, but it is still a topic that has been little explored in the context of jellyfish galaxy tails. The approach taken by \cite{giunchi2023-2} regarding the morphology of clumps nested by bigger star-forming complexes is also supported by this scenario. But here the focus is a little different: our analysis is about the multiplicity of subclumps within regions. We identify structures containing two or more closely peaks and quantify their fraction in our sample (see Figure \ref{fig:number-multiple}). These multiple-peaked structures are not distinguishable in all filters or in images convolved with wider PSFs.

According to several studies, clumps may be formed either from violent disk instability \citep[][in situ]{Agertz2009, Dekel2009, Genzel2011} or from minor mergers \citep[e.g.,][ex situ]{mandelker2014, Guo2015, Ribeiro2017}.
In addition, recent simulations of early galaxies show that clumps may undergo further growth, migration, merging, or dispersal, with feedback influencing their evolution and survival \citep[e.g.,][]{das2026} and that clumpiness levels varies with time, reaching highest levels during intense starburst episodes \citep[e.g.,][]{wang2026}. This demonstrates how complex the formation and evolution of clumps are. The case of multiple clumps is even more complicated, and there is a debate as to whether these regions originate from the fragmentation of a larger structure or the aggregation of smaller ones \citep{faure2021}. In the specific case of jellyfish galaxies, we argue in favor of the scenario in which they fragment into smaller structures during the process of ram-pressure stripping. In a general context, regions within molecular clouds become gravitationally unstable and begin to collapse, since there is some initial perturbation which helps to trigger fragmentation. This perturbation can be turbulence, collisions between clouds, stellar feedback (for a review, see \citealt{chevance2020}). We consider that ram-pressure stripping can also act as an external perturbation, compressing the gas, inducing shocks and hydrodynamical instabilities, which then lead to fragmentation and the formation of smaller star-forming regions. 

There are not yet enough studies on this very specific scenario, but \cite{sparre2023} show in their simulations of ram-pressure-stripped galaxies that the gas in the tail region is very fragmentative, and explain this is consistent with shattering driven by radiative cooling. Our finding that there are more clumps with multiple substructures in the tail than in the disk could also be explained by this scenario. \cite{moretti2020, moretti2026} also highlight the role of ram pressure after detecting molecular gas decoupled from the stars in the disk and a large amount of it in the tails of the galaxy JW100. However, they argue that this gas is likely not forming stars, but rather dispersing into the ICM. 

Therefore, more investigations combining high-resolution hydrodynamical simulations and observations of the multiphase gas and stellar populations in jellyfish galaxies are needed to constrain the formation, evolution and fate of clumps in the stripped tails.

\section{Conclusions} \label{sec:conclusions}

In this work, we investigated 867 star-forming clumps in the disks and tails of 15 jellyfish galaxy candidates across four galaxy clusters: Abell 2744, Abell 370, Abell S1063, and MACS J0416. Using Hubble Space Telescope and James Webb Space Telescope observations, we applied a multiband technique to identify the star-forming regions and performed spectral energy distribution (SED) fitting to derive their physical properties.

Our results show that tail clumps are, on average, younger, less massive and dense, bluer, and less affected by dust attenuation than disk clumps. A difference of 0.56 dex
and 0.60 dex, was found in mass and surface mass density values, respectively.
The two populations also occupy slightly different distribution in color–color space. We also showed that the properties vary as the galactocentric distance increases, especially stellar mass and dust attenuation, indicating  variations in the characteristics of star-forming regions along the stripped material. 

When analyzing the age gradient in the tails, we also present additional evidence supporting the fireball model. In nine tails from our sample ($\sim 20.5\%$), there is a spatial sequence of clumps ranging from the oldest, near the disk, to the youngest, at the end of the tail.

We also find a higher incidence of multiple-peaked regions in the tails than in the disks, revealing a complex internal morphology in these structures. Although this result is consistent with the finding of other studies about the presence of substructures within larger star-forming regions, their origin remains uncertain. We argue that fragmentation occurs during the ram pressure stripping process. In addition to this, the lower stellar masses of tail clumps make them far more likely to not survive and disrupt as time goes by, contributing to the intracluster light (ICL). Further observational and theoretical studies are needed to investigate the formation, evolution, and fate of the clumps, as well as the influence of the cluster environment on their properties and survival. Obtaining more information about clump populations allows a clearer distinction between environmental effects and those driven by the individual evolutionary processes in the galaxies.

Tables listing the physical and morphological properties of the clumps will be available, as will \textsc{jellyscope}, a \href{https://huggingface.co/spaces/EAT-Prototypes/jellyscope}{tool} for visualizing the data and results.

\begin{acknowledgments}
We thank Miriani G. Pastoriza for interesting discussions. We thank André S. Luckmann for developing \textsc{jellyscope}, an interactive tool for visualizing the clumps in our sample.
AW acknowledges support from CAPES – Funding Code 001.
ACS acknowledges support from FAPERGS (grants 23/2551-0001832-2 and 24/2551-0001548-5), CNPq (grants 314301/2021-6, 312940/2025-4, 445231/2024-6, and 404233/2024-4), and CAPES (grant 88887.004427/2024-00).
AEL acknowledges funding from the European Union's Horizon Europe programme under Grant Agreement No.~101183153 (WST). 

The authors used generative AI (Claude Opus 5.5, GPT-6.) assistants for programming support. The authors take full responsibility for the content of this work.
 
\end{acknowledgments}

\vspace{5mm}
\facilities{HST, JWST. All data in this work is publicly available in the Dawn JWST Archive (Abell S1063), in the UNCOVER website (Abell 2744), and in the CANUCS website/Mikulski Archive for Space Telescopes (MAST) (Abell 370, MACS 0416) via \href{https://doi.org/10.17909/18nv-np70}{doi:10.17909/18nv-np70}.}

\software{astropy \citep{2013A&A...558A..33A,2018AJ....156..123A} }

\appendix

In this appendix, we present some additional information and analyses.

\section{Appendix A} \label{sec:appendix}

\begin{figure*}[htbp]
    \centering
    \includegraphics[width=1.0\textwidth]{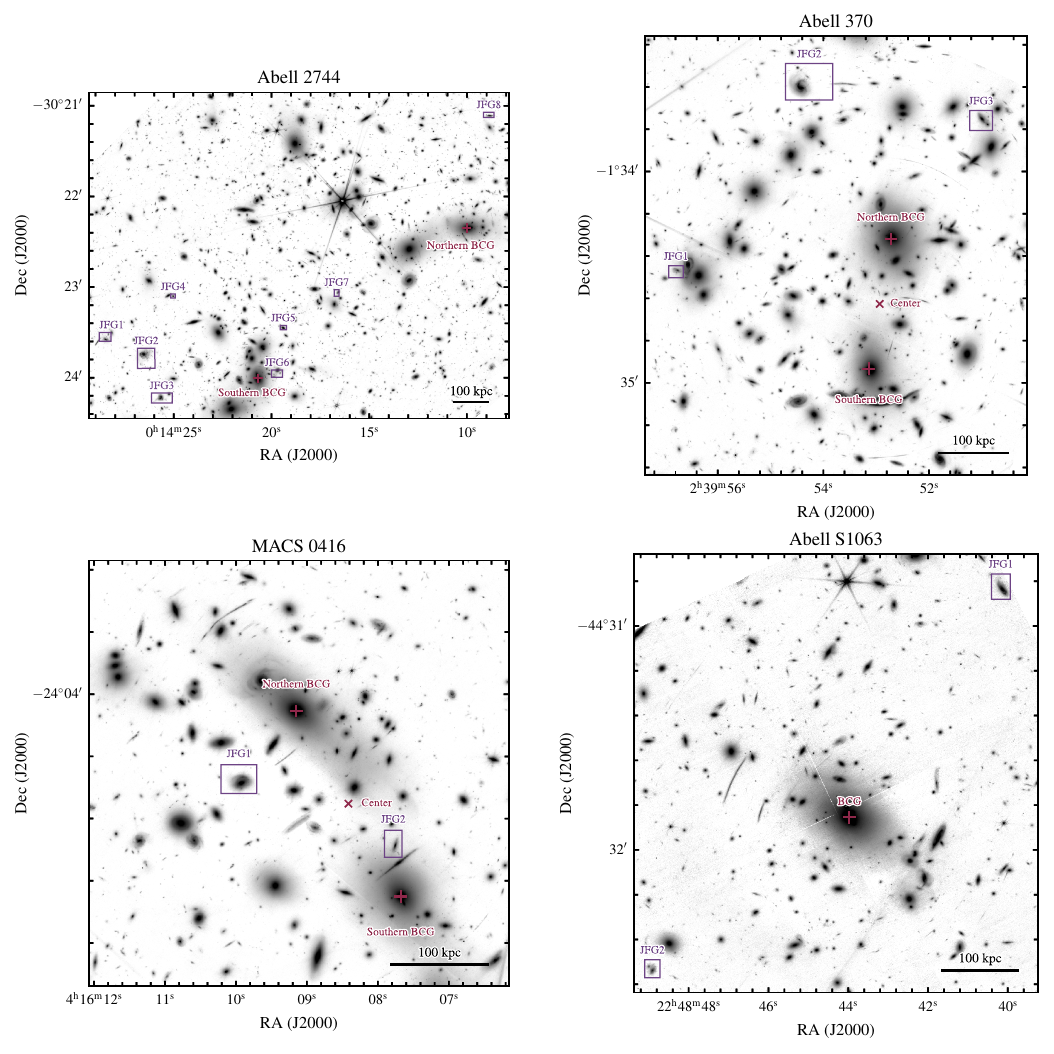}
    \caption{Part of the Abell 2744, Abell 370 (top row), MACS 0416, and Abell 1063 (bottom row) clusters, with the purple boxes marking the locations of the jellyfish galaxies in this study and the magenta markers indicating the positions of the BCGs and the cluster centers. Note that the centers are the midpoints within clusters that have two very close BCGs; see the explanation in Section \ref{sec:data}.}
    \label{fig:loc}
\end{figure*}

In Figure \ref{fig:loc}, we show the locations of the jellyfish galaxies in the clusters in purple, as well as the locations of the BCGs and the cluster centers (see Section \ref{sec:data}) in magenta.

\section{Appendix B} \label{sec:appendix_b}

\begin{figure*}[htbp]
    \centering
    \includegraphics[width=1.0\textwidth]{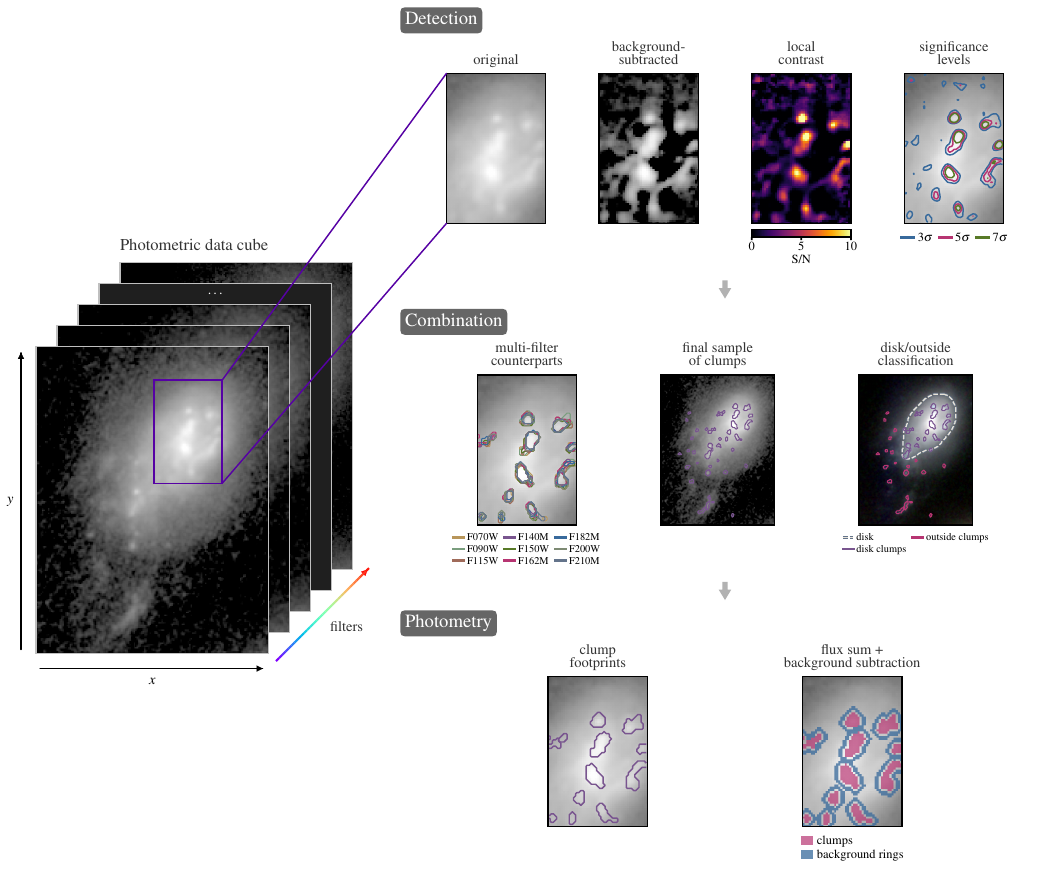}
    \caption{Pipeline workflow. The method consists of three parts: the first part identifies overdensities in a contrast map for each filter, based on a given significance level. The second step involves combining the individual detections, defining clumps as the same structures detected across multiple filters. The final catalog of clumps is then divided between those belonging to the disk and outside clumps, based on a mask that defines the edges of the disk. The third part is photometry, using the sum of the pixels in the clumps' footprints, with ring background subtraction.}
    \label{fig:workflow-folklore}
\end{figure*}

In this section, we explain in detail how we detected clumps in our sample of jellyfish galaxies using the \textsc{folklore} (Finding Overdensities and Luminous Knots via LOcal contRast Estimation) code, a Python package for detecting star-forming clumps in multi-band photometric data cubes \citep{wille_folklore}. The pipeline workflow is shown in Figure \ref{fig:workflow-folklore}. 

The first step is performed independently on each slice of the data cube, corresponding to an individual photometric band. For each image, the pipeline first estimates the large-scale background level and the local background noise ($\sigma$ map). The background-subtracted image is normalized by the local noise map to generate a contrast map, which highlights significant local overdensities. Candidate clumps are initially identified on these contrast maps through significance-based thresholding. Since the detection is carried out independently in each filter, false structures may be identified. Therefore, the second step is the combination: only those that appear in at least three filters are selected as candidates for true clumps, and the clump footprint is defined as the union of the segmentation masks obtained in the all filters.

The algorithm then separates the clumps belonging to the disk from those in the outer regions of the galaxy (the tail and neighboring structures outside the galaxy, which must then be filtered out and excluded so that the analysis is restricted to the tail). For this, we set the coordinates of the center of the galaxy as a reference and expands a mask. The final galactic disk mask corresponds to the connected region enclosing the center at the lowest threshold level, defined as a certain $\sigma$ above the background.

Once the final clump detection catalog has been established, the resulting footprints are propagated to the complete multiwavelength photometric data cubes, including both JWST and HST observations, which have been homogenized to a common pixel scale (0.040 arcsec/pixel) and astrometric reference frame. Photometric measurements are then performed for each clump using aperture photometry with local background subtraction. The flux in each filter is measured by summing the pixel values within the detection footprint (purple regions in ``final sample of clumps" panel in Figure \ref{fig:workflow-folklore}), after subtracting the background estimated as the median of pixels in an annular region (2-4 pixels) surrounding each clump. The photometric uncertainty was estimated as $\sigma_\mathrm{bg} \sqrt{N_\mathrm{pix}}$, where 
$\sigma_\mathrm{bg}$ is the standard deviation of the background pixels and $N_\mathrm{pix}$ is the number of pixels in the clump aperture. We also added a 5\% uncertainty in quadrature to the photometry measurements for each filter, as in \cite{benotto2025}.

\section{Appendix C} \label{sec:appendix_c}

As mentioned in the section \ref{subsec:trends_properties}, differences in clump selection criteria and SED-fitting parameters may affect the derived properties. To assess the consistency of our methodology, we applied our analysis procedure to JO206 ($z = 0.05$), one of the jellyfish galaxies studied by \cite{werle2024}. This galaxy was selected because it has a extended tail with numerous star-forming clumps. 

\begin{figure*}[htbp]
    \centering
    \includegraphics[width=1.0\textwidth]{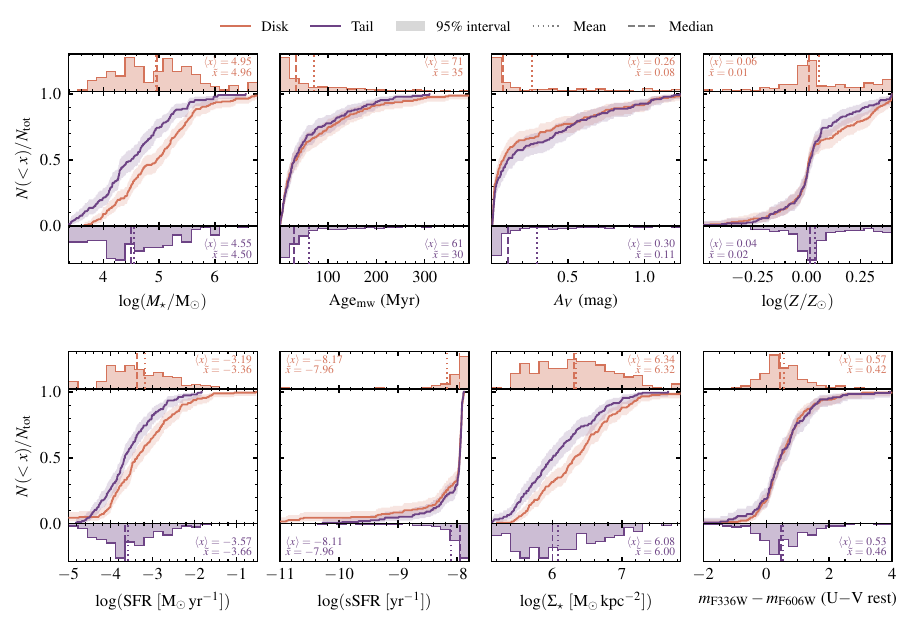}
    \caption{These panels show six properties derived from the SED fitting: mass, age, dust attenuation, metallicity, star formation rate, and specific star formation rate and, from the detection, surface mass density and color, for the galaxy JO206, in the same way as shown in Figure \ref{fig:hists}. Properties of disk clumps are in blue and tail clumps are in purple.}
    \label{fig:gasp-properties}
\end{figure*}

We retrieved the HST images in the F275W, F336W, F606W, F680N, and F814W filters and combined them into a multi-band data cube using \textsc{lightstack}, following the same procedure adopted for our main sample, with galactic extinction also applied. Then, clump detection was performed using our contrast-map-based methodology. The clumps were filtered using the same selection criteria adopted for our sample (section \ref{subsec:detection}). However, given the available filters for JO206, the color selection was based on F606W - F814W, which approximately corresponds to the rest-frame color equivalent of the F115W - F090W selection used for our sample. With this, we obtained a final sample of 330 clumps in JO206, with 177 disk clumps and 153 tail clumps. Finally, we performed SED fitting using the same configuration adopted for our sample (section \ref{subsec:sed}). The results are presented in Figure \ref{fig:gasp-properties}. The median stellar ages derived for the tail clumps (30 Myr) are in good agreement with those reported by \cite{werle2024}.

\begin{figure}[htbp]
    \centering
    \includegraphics[width=\textwidth]{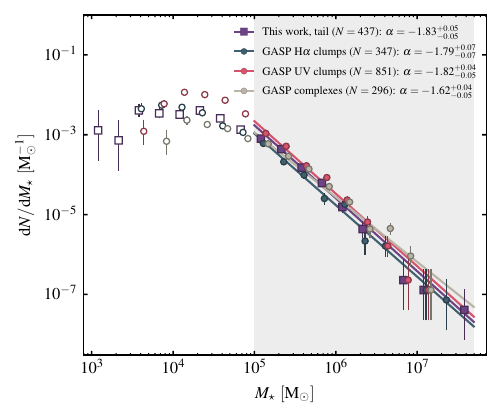}
    \caption{Mass function for clumps in the tails of our sample (Abell 2744, Abell 370, MACS 0416 and Abell S1063, in purple), H$\alpha$-clumps, UV-clumps, and star-forming complexes (blue, pink, gray) in the tails of the 6 jellyfish galaxies studied by \cite{werle2024}. The slope of the mass function was calculated over the range shown in gray,  between $10^5,\mathrm{M}_\odot$ (below which the samples are incomplete) and the most massive clump of our tail sample, so that all samples are fitted over the same mass interval.}
    \label{fig:mass-function}
\end{figure}

As an additional consistency check, we compared the clump mass functions obtained for our sample (in purple) with those derived by \cite{werle2024} for their sample, using the publicly available catalogue provided by the authors. The comparison is presented in Figure \ref{fig:mass-function} and the mass functions show good agreement, despite the difference in classification of the objects: we treat all detected star-forming structures as clumps, and they divided it in H$\alpha$-clumps, UV-clumps, and star-forming complexes.

Based on these tests, we consider our results to be similar to those of other studies of clumps in jellyfish galaxies.

\bibliography{refs}{}
\bibliographystyle{aasjournal}

\end{document}